# Co-Catalyst-Free Photocatalysis of Black High-Entropy Perovskite Rich in Intrinsic Oxygen Vacancies

Chenbo Gao[1,2,3], Jacqueline Hidalgo-Jiménez[2], Ho Truong Nam Hai[2,3], Chao Gao[1], Hui Huang[1,*], Kaveh Edalati[2,3,*]

[1]Faculty of Metallurgical and Energy Engineering, Kunming University of Science and Technology, Kunming 650093, China
[2]WPI, International Institute for Carbon-Neutral Energy Research (WPI-I2CNER), Kyushu University, Fukuoka, 819-0395, Japan
[3]Department of Automotive Science, Kyushu University, Fukuoka, 819-0395, Japan

High-entropy perovskites offer a versatile platform for photocatalyst design due to their compositional flexibility, entropy stabilization, and inherent lattice strain. Black oxides are also considered promising candidates for photocatalysis due to their large light absorbance and abundant active sites. However, the integration of high-entropy photocatalysts and black oxides remains unexplored. Here, we introduce a black high-entropy perovskite, $(Sr_{1/2}Ba_{1/2})(Ti_{1/3}Fe_{1/3}Sn_{1/3})O_3$, based on $ABO_3$-type $BaTiO_3$, and synthesize it via two routes: high-pressure torsion (HPT) and the sol-gel. The substitution of trivalent $Fe^{3+}$ with a $d^5$ electronic configuration in the tetravalent B sites creates intrinsic oxygen vacancies (5.5%) responsible for the black color and large light absorption. Both synthesis routes yield single-phase cubic perovskites with homogeneous elemental distribution, although the HPT-processed sample exhibits enhanced lattice strain, abundant grain boundaries, and a higher oxygen vacancy concentration. The black perovskite demonstrates co-catalyst-free photocatalytic hydrogen ($H_2$) evolution from water ($H_2O$) splitting (~20 times higher than reference $BaTiO_3$) as well as carbon dioxide ($CO_2$) reduction to carbon monoxide (CO) and methane ($CH_4$), attributed to suitable band structure and abundant active sites. While the synthesis route influences the initial reaction kinetics, the overall photocatalytic yields remain similar between the two routes. This study establishes black high-entropy perovskites as promising catalysts for co-catalyst-free solar-to-fuel conversion.

*Corresponding authors
K. Edalati, email: kaveh.edalati@kyudai.jp
H. Huang, email: huihuanghan@kust.edu.cn

# 1. Introduction

Photocatalytic water splitting and $CO_2$ reduction are important approaches for solar energy conversion, clean hydrogen production, and the utilization of carbon resources [1]. In photocatalytic processes, semiconductor materials absorb light energy to generate electrons and holes. Photo-generated electrons can participate in $H_2$ production or $CO_2$ reduction, while photo-generated holes participate in water oxidation or are consumed by sacrificial agents [2]. However, these reactions are typically limited by factors such as insufficient light absorption, severe charge carrier recombination, slow surface reaction kinetics, and the necessity of precious co-catalysts [3]. Therefore, the development of co-catalyst-free photocatalytic materials with suitable band structures and effective surface reaction sites remains crucial.

$ABO_3$-type perovskite oxides are characterized by compositional flexibility, structural stability, and tunable cations at the A (divalent) and B (tetravalent) sites and have attracted widespread attention in the fields of photocatalytic water splitting, $CO_2$ reduction, and environmental catalysis [4,5]. Recent studies have further demonstrated the potential of perovskite-based materials for photocatalytic hydrogen evolution [5]. By modulating the type, valence, and coordination environment of the A- and B-site cations in perovskites, it is possible to alter the intrinsic oxygen vacancies, $BO_6$ octahedral structure, metal–oxygen bond strength, bandgap width, and band edge positions. These alterations can influence the generation, migration, and surface reaction processes of photo-generated charge carriers in perovskites. Recent studies on the doping engineering of perovskite oxides have also demonstrated that ionic modulation can effectively influence oxygen vacancy formation, light absorption, charge separation, and photocatalytic hydrogen production performance [6,7]. However, compositional tuning via doping in traditional dual-cation perovskite oxides yields only limited improvements in performance. Further expanding the compositional design to multiple-cation perovskites remains key to enhancing their photocatalytic performance.

Since 2020 [7], high-entropy oxides, including high-entropy perovskites [8], have provided new insights into the design of multiple-cation oxide photocatalysts [9]. Recent studies on high-entropy catalytic materials have also highlighted the important effects of multicomponent local environments and structural regulation on catalytic behavior [10,11]. The solid solution of multiple cations within the same crystal lattice can introduce higher configurational entropy, leading to lattice distortion, local chemical disorder, defects, and multicomponent synergistic cocktail effects. These structural features are expected to modulate light absorption behavior, bandgap positions, surface adsorption capacity, and carrier transport processes, thereby improving photocatalytic reaction performance [9]. As a result, some particular high-entropy oxides can exhibit co-catalyst-free photocatalytic hydrogen evolution [12]. Previous studies have also shown that high-entropy oxides hold application potential in $CO_2$ photoreduction and $CO_2$ hydrogenation reactions, with their activity closely related to compositional tuning and surface structure [13], and particularly electronic configuration [14,15]. Incorporating high-entropy design into perovskite oxides can further expand the compositional space of $ABO_3$ photocatalytic materials and provide new pathways for constructing intrinsic reaction sites such as oxygen vacancies and regulating electronic structures. Particularly, replacing B-site tetravalent cations with lower-valence cations is expected to generate a large fraction of intrinsic oxygen vacancies [6] and potentially black high-entropy perovskites.

In addition to compositional design, the synthesis route is also a key factor influencing the structure and performance of high-entropy oxides [16]. For example, the sol-gel method typically facilitates the uniform mixing of precursors at the molecular or nanoscale and yields excellent compositional homogeneity and crystallinity [17]. In contrast, high-pressure torsion (HPT), a method widely used for the synthesis of high-entropy catalysts, can introduce strong shear deformation, grain refinement, lattice strain, and high-density grain boundaries into powder mixtures [18]. Previous studies have shown that HPT can not only synthesize new catalysts but also alter the light absorption, charge separation, and surface reactions by introducing lattice strain and oxygen vacancies [18]. Formation of vacancy-rich black oxides and oxynitrides by HPT is a major advantage [19,20] because such black oxides are of interest in photocatalysis [21-23]. For high-entropy perovskite photocatalysts, different synthesis routes are expected to lead to distinct phase formation processes, microstructures, defect structures, surface oxygen species, and electronic band alignments, which in turn may affect photocatalytic behavior. However, there is a lack of comparisons regarding the relationship between the synthesis routes and photocatalytic performance of high-entropy perovskites. Moreover, there are no attempts to combine the concept of high-entropy perovskites and black oxides for photocatalysis.

Based on the above considerations, this study introduces $(Sr_{1/2}Ba_{1/2})(Ti_{1/3}Fe_{1/3}Sn_{1/3})O_3$, a modified form of $BaTiO_3$, as a new black high-entropy perovskite and synthesizes it using HPT and sol-gel methods to elucidate how different synthesis routes modulate the photocatalytic behavior. The Sr/Ba dual cations with $s^0$ electronic configuration and a valence of 2 in the A site facilitate the regulation of the perovskite lattice frame [3]. The multi-B-site design with mixed $d^0$ (Ti with a valence of 4), $d^5$ (Fe with a valence of 3) and $d^{10}$ (Sn with a valence of 4) offers the potential to modulate the electronic structure, surface chemical environment, and oxygen-related defects [14,15]. Adding Fe with a valence of 3 in the B site generates a large concentration of oxygen vacancies, which can lead to the formation of a black oxide. The study further evaluates photocatalytic hydrogen production performance without precious-metal co-catalysts and the ability to photoreduce $CO_2$ to produce CO and $CH_4$. The findings not only show the photocatalytic activity of the designed material and elucidate the relation between the synthesis route and photocatalytic performance but also provide new insights for designing vacancy-rich black photocatalysts with mixed $s^0 + d^0 + d^5 + d^{10}$ electronic configuration for hydrogen production and $CO_2$ conversion without precious-metal co-catalysts.

## 2. Experimental

### 2.1 Synthesis by HPT Method

Five commercially available oxide powders, namely, rutile-type $TiO_2$ (99.8%), $BaO_2$ (99%), $SrO_2$ (98%), $SnO_2$ (99.9%), and $Fe_2O_3$ (99.8%), were manually mixed in acetone using a mortar for 30 min to ensure thorough blending, resulting in a mixture with the overall composition $(Sr_{1/2}Ba_{1/2})(Ti_{1/3}Fe_{1/3}Sn_{1/3})O_3$. Subsequently, the powder mixture was pressed into discs with a diameter of 1 cm and a height of 0.08 cm under a pressure of 0.3 GPa. The pressed discs were subjected to three cycles of rotational mixing at room temperature using the HPT method, at a pressure of 6 GPa and a rotational speed of 1 rpm. For more information about the HPT method, the reader is referred to Ref. [24]. The HPT facility had two circular anvils (upper and lower) with a diameter of 5 cm and a height of 5 cm, made of the WC-11Co (wt%) composite. On the surface of each anvil, there was a circular flat-bottomed hole with a diameter of 1 cm and a height of 0.025 cm to place the samples. After placing the sample on the hole of the lower anvil, the lower anvil was moved up using a hydraulic press to touch the upper anvil under a pressure of 6 GPa. The lower anvil was then rotated with respect to the upper anvil using an electric motor for 3 rotations. The resulting sample was manually pulverized again, and the above HPT process was repeated to ensure mixing of the starting powder materials at the nanoscale. The final disc was pulverized once more and calcined in a furnace at 1373 K for 1 day to achieve cation mixing at the atomic scale. After calcination, the oxide was subjected to HPT treatment for 3 rotations and calcined again at 1373 K for 1 day to enhance the elemental distribution at the atomic scale.

## 2.2 Synthesis by Sol-Gel Method

$(Sr_{1/2}Ba_{1/2})(Ti_{1/3}Fe_{1/3}Sn_{1/3})O_3$ high-entropy perovskite samples were prepared via the sol-gel method. $Ba(NO_3)_2$ (99.9%) and $Sr(NO_3)_2·4H_2O$ (99.9%) were used as the Ba and Sr sources, respectively, $Fe(NO_3)_3·9H_2O$ (99.9%) as the Fe source, $SnCl_4·5H_2O$ (98%) as the Sn source, and tetraisopropyl titanate (TTIP) as the Ti source. The metal precursors were weighed out according to the target stoichiometric ratio of Ba: Sr: Ti: Fe: Sn = 1/2:1/2:1/3:1/3:1/3.

First, $Ba(NO_3)_2$, $Sr(NO_3)_2·4H_2O$, and $Fe(NO_3)_3·9H_2O$ were dissolved in 70 mL of ultrapure water and stirred in a 343 K water bath to obtain a homogeneous metal salt solution. Anhydrous citric acid was then added as a complexing agent at a 1:1 molar ratio to the total metal cations, and stirring was continued to promote metal ion complexation.

Since both $SnCl_4·5H_2O$ and TTIP are prone to hydrolysis, they were not added directly to the aqueous system. $SnCl_4·5H_2O$ was first dissolved in an appropriate amount of anhydrous ethanol or isopropanol to form a solution of Sn precursor alcohol. Similarly, TTIP was dissolved in an appropriate amount of anhydrous ethanol or isopropanol to form a Ti precursor alcohol solution. Subsequently, the Sn precursor solution and the Ti precursor solution were slowly added dropwise, respectively, to a mixed solution of metal salts and citric acid while maintaining a temperature of 343 K and continuous stirring. This procedure reduced the risk of localized hydrolysis and precipitation and promoted uniform complexation of the Ba, Sr, Ti, Fe, and Sn components. After the addition was complete, stirring was continued for 3 h until a homogeneous sol was formed.

The resulting sol was transferred to an oven at 393 K and dried for 1 day to obtain a dry gel precursor. The dried precursor was ground and then placed in a muffle furnace for heat treatment. First, it was held at 473 K for 2 h to remove residual solvents and some organic components. It was then heated at a rate of 5 K $min^{-1}$ to the target sintering temperature and held at that temperature for 6 h in an air atmosphere to promote the decomposition of organic matter and the formation of the perovskite phase. After cooling naturally to room temperature, the sintered product was removed and ground again, ultimately yielding a uniform $(Sr_{1/2}Ba_{1/2})(Ti_{1/3}Fe_{1/3}Sn_{1/3})O_3$ powder.

## 2.3 Materials Characterization

X-ray diffraction (XRD) using the K$\alpha$ radiation of Cu was employed to evaluate changes in the crystal structure during the synthesis process. Furthermore, Raman spectroscopy using a laser (wavelength: 532 nm) was used to analyze the vibration modes of the synthesized samples.

The oxidation states of cations were determined by X-ray photoelectron spectroscopy (XPS) using the K$\alpha$ radiation of Al.

The uniformity of microstructure and elements was assessed using a scanning electron microscope (SEM) coupled with an energy-dispersive X-ray spectrometer (EDS) at 15 kV. The microstructure was examined at higher magnification using transmission electron microscopy (TEM) with bright-field (BF) images, dark-field (DF) images, selected area electron diffraction (SAED), high-resolution (HR) images and fast Fourier transform (FFT) at 200 kV. The TEM samples were made by dispersing crushed samples onto carbon-coated TEM grids.

Electron paramagnetic resonance (EPR) spectroscopy with a frequency of 9.4688 GHz was utilized to examine oxygen vacancies.

The light absorbance of the catalyst was measured using a UV-visible spectrophotometer, and the bandgap was subsequently estimated based on the Kubelka-Munk theory. Ultraviolet photoelectron spectroscopy (UPS) measurements were performed utilizing a UV lamp of He, and the valence band top position was determined at a bias voltage of −5 V.

## 2.4 Photocatalytic Performance Evaluation

The activity of $(Sr_{1/2}Ba_{1/2})(Ti_{1/3}Fe_{1/3}Sn_{1/3})O_3$ was tested via two different photocatalytic reactions: hydrogen production through water splitting and methane production through $CO_2$ conversion. In the hydrogen production experiment, irradiation tests were conducted on three different solutions: (i) 50 mg of catalyst and 27 mL of $H_2O$, (ii) 50 mg of catalyst, 27 mL of $H_2O$, and 3 mL of methanol (as a hole scavenger), and (iii) 50 mg of catalyst, 27 mL of $H_2O$, 3 mL of methanol, and 0.25 mL of 0.01 M $H_2PtCl_6 \cdot 6H_2O$ as a source of Pt co-catalyst. $H_2$ production experiments were conducted in a 0.146 L reactor under complete-arc irradiation from a 300 W Xe lamp, with an irradiation intensity of 1.5 W $cm^{-2}$. The product gas was analyzed using a Shimadzu GF-8A gas chromatograph. The tests were conducted as a single 180-min cycle, during which the hydrogen content was quantified every 30 min. In addition, three consecutive cycle tests were conducted to assess the reusability of the catalyst. Each cycle was conducted for 180 min under the same manually operated photocatalytic setup.

For $CO_2$ conversion, testing was performed under a set of fixed conditions utilizing 100 mg of perovskite, 4.2 g of $NaHCO_3$, and 0.500 L of pure $H_2O$. This solution was inserted into a 0.858 L quartz reactor connected to two metallic tubes: a tube for injecting $CO_2$ (rate: 30 mL $min^{-1}$), and the other serving as an outlet pipe connected to two gas chromatographs. One of the gas chromatographs (Shimadzu GF-8A) was used to quantitatively determine the $H_2$ concentration, while the other (GL Science GC-4000Plus) was used to quantitatively determine the CO and $CH_4$ concentrations. A methanizer was installed upstream of the second gas chromatograph to improve the detection limit. A high-pressure Hg lamp (400 W and 0.23 W $cm^{-2}$) was inserted inside the photoreactor to serve as the light source. The homogeneity and temperature of the materials inside the reactor were guaranteed by a magnetic stirrer and a water chiller. Before irradiation, the solution was allowed to stand for 60 min while injecting $CO_2$. In addition, blank tests were conducted under irradiation but without adding a catalyst to verify that no reaction products were formed.

# 3. Results

### 3.1. Phase and Local Structural Features

Fig. 1 shows the crystal structure evolution, Rietveld refinement results, and local Raman vibrational characteristics of $(Sr_{1/2}Ba_{1/2})(Ti_{1/3}Fe_{1/3}Sn_{1/3})O_3$. Fig. 1a shows the XRD profiles of the sample during the step-by-step synthesis using the HPT process. The as-received powder exhibits multiple sharp and complex diffraction peaks, indicating that the starting material still consists of different precursor phases. After HPT treatment, the diffraction peaks broaden noticeably, and the peak intensities decrease significantly. Previous studies on high-entropy oxides and ceramics using HPT have also shown that HPT treatment leads to broadening of XRD peaks, and this phenomenon is typically associated with reduced grain size, defect introduction, and lattice strain [18,24]. After sintering, the complex diffraction peaks in the original powder largely disappear, and a new set of main diffraction peaks emerges. These diffraction peaks can be attributed to the $Pm\overline{3}m$ cubic perovskite structure. These XRD analyses indicate that Sr, Ba, Ti, Fe, and Sn cations have been successfully incorporated into a single perovskite lattice. Following further HPT treatment, the sample retains the $Pm\overline{3}m$ main phase structure, but the diffraction peaks broaden again. This indicates that mechanical deformation reintroduced lattice strain and local structural refinement. After the final sintering, the diffraction peaks become sharp again, and their positions remain consistent with those of the $Pm\overline{3}m$ phase. These results demonstrate that repeated HPT and sintering processes can effectively promote the formation of multi-cation perovskites with the cubic structure.

Fig. 1b and 1c show the Rietveld refinement results for samples prepared by the HPT method and the sol-gel method, respectively. The measured and calculated diffraction patterns for both samples show good overall agreement, and the main diffraction peaks can be ascribed to the $Pm\overline{3}m$ cubic perovskite structure with lattice parameters of $a = b = c = 4.006$ Å, despite some peak broadening. The bottom difference curves are reasonably flat, indicating that the cubic model accurately reflects the crystal structure. In Fig. 1c, the diffraction peaks of the sol-gel sample are sharper, indicating that this sample exhibits a larger crystallite size [25]. The images of the two samples are included as insets in Fig. 1b and 1c, indicating their black color. Black color is indicative of color centers such as oxygen vacancies [20-23].

Fig. 1d shows the Raman spectra of samples prepared by the HPT and sol-gel methods. Both samples exhibit E(TO), $A_1$(TO), and $A_1$(LO)/E(LO) vibrational modes, which are consistent with the $Pm\overline{3}m$ cubic perovskite structure [26,27]. The E(TO) mode in the low-wavenumber region is typically associated with cation displacement at the A site and lattice soft-mode vibrations [26]. The $A_1$(TO) mode in the medium-wavenumber region primarily reflects the vibrational behavior of the $BO_6$ octahedra [8]. The strong $A_1$(LO)/E(LO) modes in the high-wavenumber region are associated with the stretching vibrations of the B–O bonds [26,27]. Since Ti, Fe, and Sn jointly occupy the B sites, the different B–O bond environments cause local structural distortions. Consequently, the Raman peaks of both samples exhibit broad characteristics. Compared to the sol-gel-prepared samples, the Raman peaks of the HPT samples are broader and have more irregular shapes. This indicates that HPT treatment introduces stronger local lattice distortion. A recent review on the Raman spectroscopy of electroceramics points out that Raman spectra are highly sensitive to residual strain, lattice defects, and short-range structural disorder [28].

A combination of XRD and Raman results shows that both HPT and sol-gel methods can be used to prepare $(Sr_{1/2}Ba_{1/2})(Ti_{1/3}Fe_{1/3}Sn_{1/3})O_3$ with a perovskite structure. The sol-gel sample exhibits sharper diffraction and Raman peak shapes, indicating a larger crystallite size with less lattice strain. In contrast, the HPT sample exhibits more pronounced peak broadening, indicating the presence of stronger microstrain and local structural disorder. Such structural differences may further influence the band structure, photogenerated carrier behavior of the samples and photocatalysis. Therefore, further comparative characterizations combining XPS, UV-vis, UPS, and photocatalytic performance were performed.

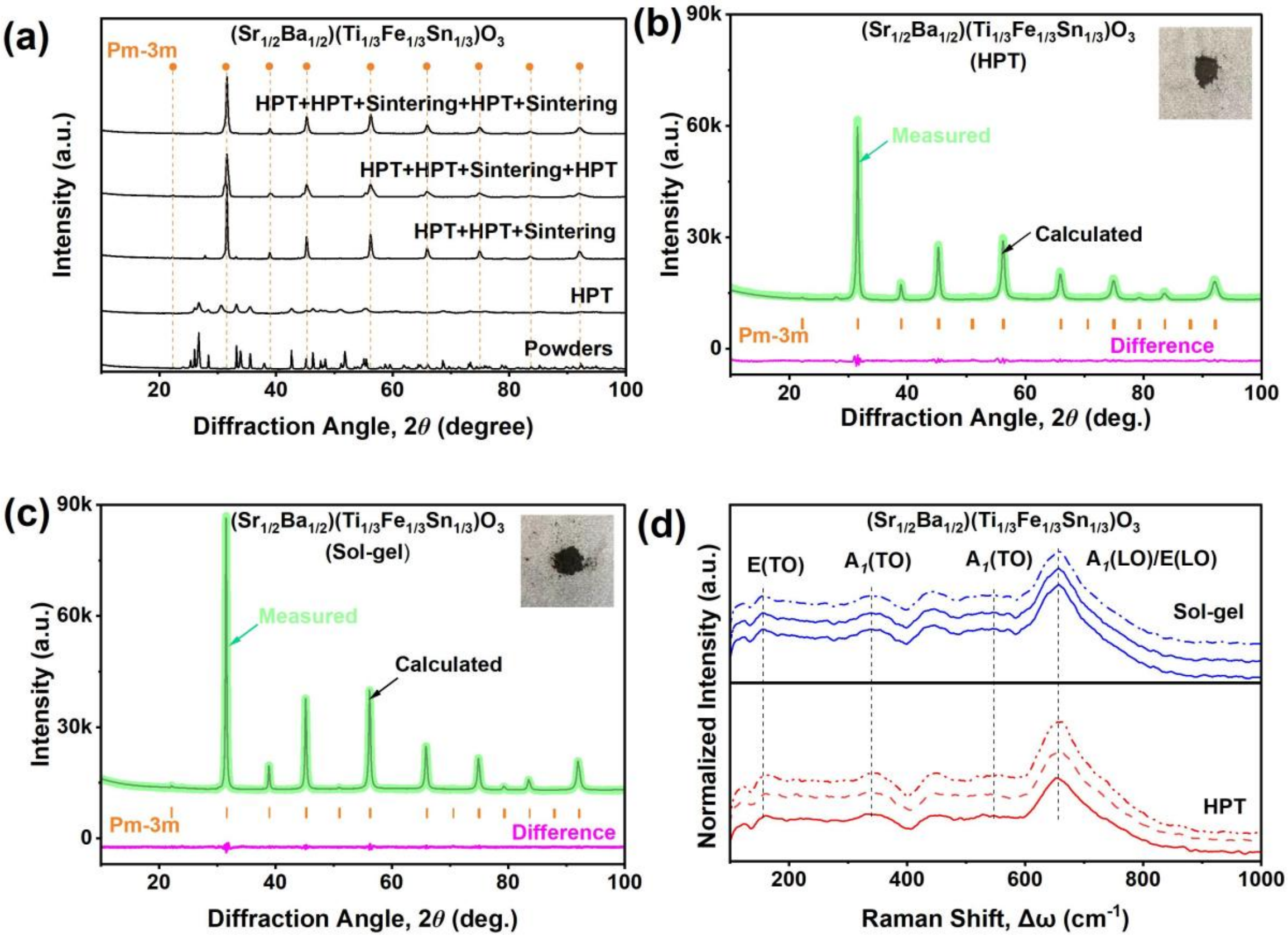

Fig. 1. Synthesis process and structural characterization of black high-entropy perovskite $(Sr_{1/2}Ba_{1/2})(Ti_{1/3}Fe_{1/3}Sn_{1/3})O_3$. (a) XRD patterns of samples at different stages of HPT and sintering processes. (b, c) XRD patterns and corresponding Rietveld refinement results for samples prepared by (b) HPT and (c) sol-gel methods. (d) Raman spectra of samples prepared by the HPT and sol-gel methods, collected at different random locations.

## 3.2. Morphology and Elemental Distribution

Fig. 2a shows the SEM micrograph, EDS spectrum and EDS elemental mappings for the HPT sample. The sample consists mainly of micropowders. The particle surfaces are relatively rough, and the particle size distribution is broad. This morphology is associated with the intense shear deformation during the HPT process, which can remain during sintering [24]. Characteristic signals of Sr (9.1 at%), Ba (10.7 at%), Ti (7.2 at%), Fe (7.1 at%), Sn (6.9 at%), and O (60.0 at%) are observed in the EDS spectrum, indicating that all target elements are present in the HPT sample with fractions close to the designed composition. The corresponding elemental mappings shows that each element exhibits a relatively continuous distribution within the observed area, with no obvious large-scale elemental segregation, although atomic-scale elemental fluctuations are unavoidable in high-entropy oxides [29]. These results indicate that the combination of HPT and sintering promotes the mixing of multicomponent precursors and leads to the formation of high-entropy oxides with relatively uniform elemental distribution in good agreement with earlier reports [24].

As shown in the SEM micrograph, EDS spectrum and EDS elemental mappings of Fig. 2b, the sol-gel samples consist primarily of larger block-like particles with smooth surfaces. Compared to the HPT sample, the sol-gel sample has slightly larger particle sizes. EDS spectroscopy also detected characteristic peaks for Sr (8.5 at%), Ba (9.2 at%), Ti (5.8 at%), Fe (6.3 at%), Sn (6.7 at%), and O (63.5 at%), indicating that the sol-gel method successfully incorporated the target elements. Elemental mappings show that the elements are distributed largely and uniformly along the particle contours on the micrometer scale. This result indicates that the sol-gel method, similar to HPT, can also achieve excellent mixing of multi-metal components. A comparison of Fig. 2a and 2b reveals that samples prepared by both methods exhibit excellent uniformity in elemental distribution without significant segregation, although the HPT sample has finer particles and rougher surfaces compared with the sol-gel sample, which exhibits larger block-like particles. Quantitative analysis of representative SEM images gives average equivalent particle diameters of approximately $d = 4.8 \pm 2.5$ μm and $d = 12.0 \pm 6.0$ μm for the HPT and sol-gel samples, respectively. Based on these particle sizes, the estimated geometric specific surface areas are approximately 0.21 $m^2$ $g^{-1}$ and 0.08 $m^2$ $g^{-1}$ for the HPT and sol-gel samples, respectively. These surface areas were calculated by considering a theoretical density of $\rho = 6.06$ g $cm^{-3}$, achieved by considering the lattice parameters and nominal composition of the perovskite, via $6/(\rho d)$.

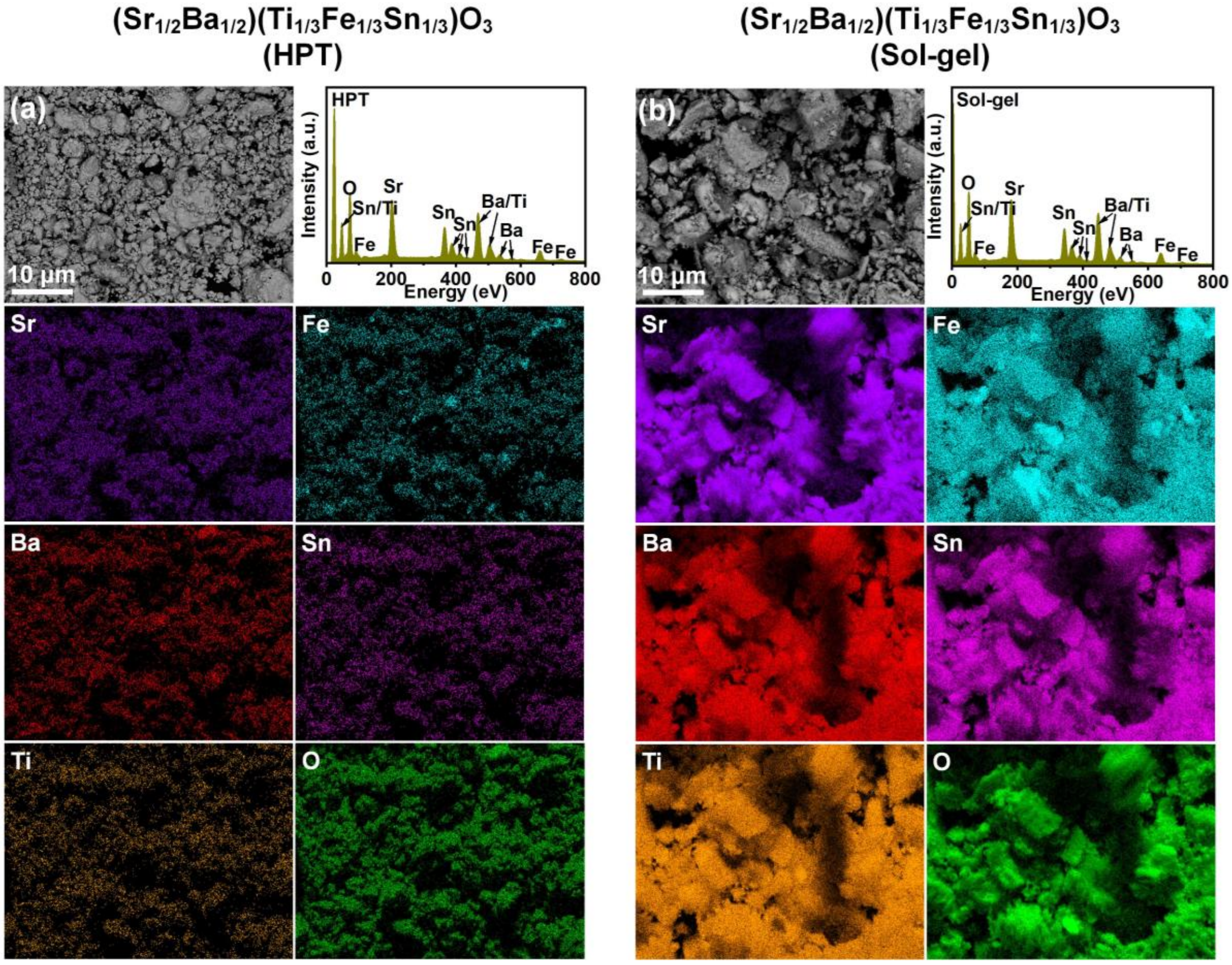

Fig. 2. Microstructural morphology and elemental distribution of black high-entropy perovskite $(Sr_{1/2}Ba_{1/2})(Ti_{1/3}Fe_{1/3}Sn_{1/3})O_3$ prepared by HPT and sol-gel methods. SEM images, EDS spectra, and elemental distribution maps of Sr, Ba, Ti, Fe, Sn, and O for (a) HPT and (b) sol-gel samples.

### 3.3. Surface Chemical States and Defect Characteristics

Fig. 3 shows the XPS spectra of the HPT sample. The Sr 3*d*, Ba 3*d*, Ti 2*p*, Fe 2*p*, and Sn 3*d* spectra show clear spin–orbit splitting peaks. These peaks correspond to $Sr^{2+}$, $Ba^{2+}$, $Ti^{4+}$, $Fe^{3+}$ and $Sn^{4+}$ oxidation states, respectively, confirming that all elements successfully entered the $ABO_3$ perovskite lattice with appropriate ionic configuration. In perovskites, cations in the A site have a valence of 2 and cations in the B site have a valence of 4. The presence of $Fe^{3+}$ with a valence of 3 rather than 4 at the B site creates a local charge imbalance relative to $Ti^{4+}$ and $Sn^{4+}$, which is expected to promote charge compensation through oxygen-vacancy-related defects. Based on charge balance calculations in the presence of $Fe^{3+}$, the intrinsic oxygen vacancy concentration is estimated to be 1/6 per formula unit of $ABO_3$, corresponding to 1/18 (5.5%) of the oxygen sites. The Ba 3*d* spectrum can be deconvoluted into low-binding-energy (Low-BE) and high-binding-energy (High-BE) components, where the former corresponds to lattice $Ba^{2+}$ and the latter is associated with surface Ba species, such as Ba–OH, undercoordinated Ba, or other Ba–O environments [30]. The O 1*s* spectrum can be deconvoluted into two components corresponding to: (i) lattice oxygen and (ii) hydroxyl or oxygen vacancies [4]. The ratio of the high-energy peak to the low-energy peak is larger than one, which is higher than the expectation for vacancy concentration. Therefore, a large fraction of hydroxyl groups should be present on the surface, suggesting that the surface of the material is quite active.

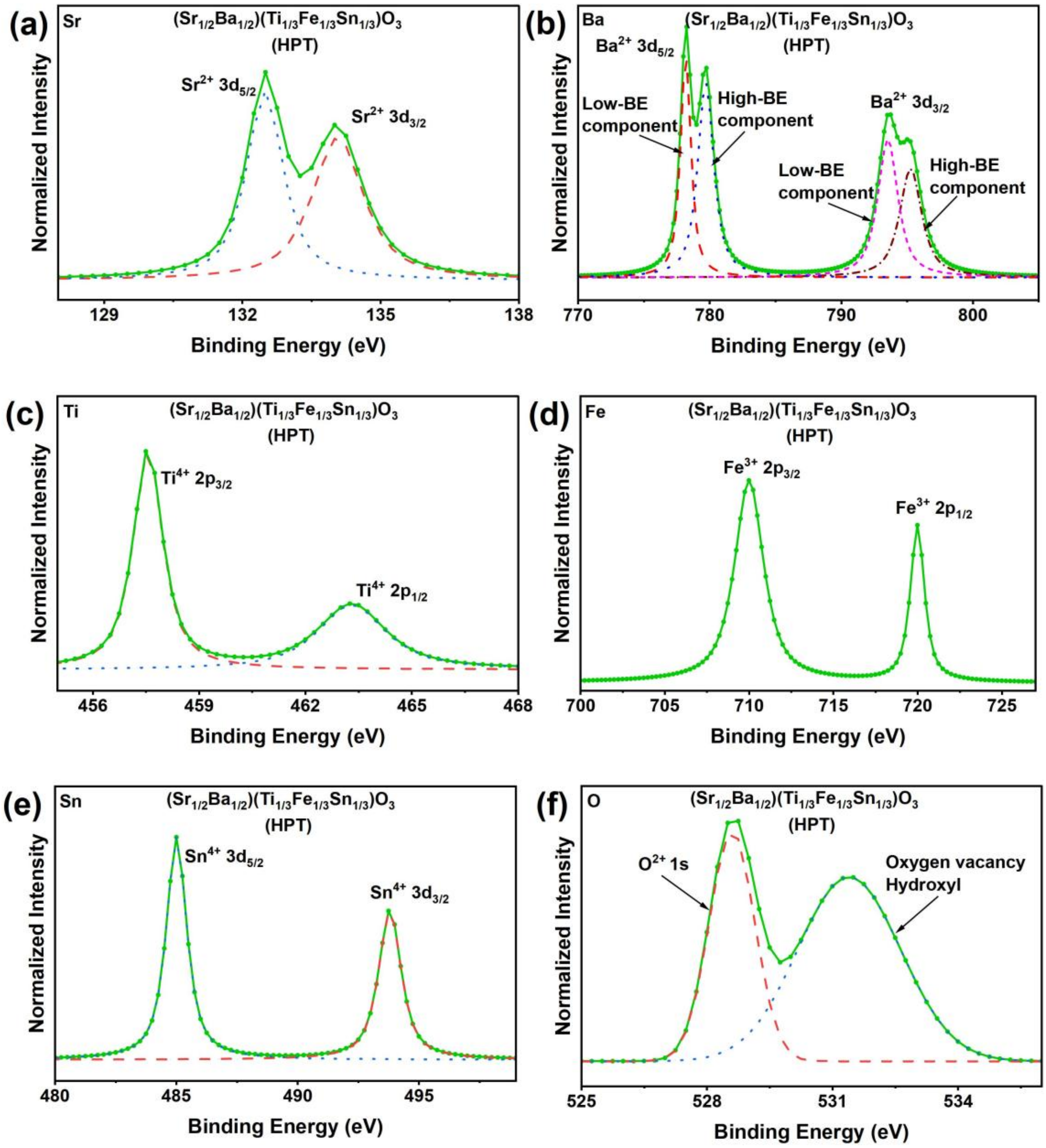

Fig. 3. The surface chemical state of elements in black high-entropy perovskite $(Sr_{1/2}Ba_{1/2})(Ti_{1/3}Fe_{1/3}Sn_{1/3})O_3$ synthesized by the HPT method. XPS spectra for (a) Sr 3*d*, (b) Ba 3*d*, (c) Ti 2*p*, (d) Fe 2*p*, (e) Sn 3*d*, and (f) O 1*s* along with the corresponding peak decomposition results.

Fig.4 shows the XPS spectra of the $(Sr_{1/2}Ba_{1/2})(Ti_{1/3}Fe_{1/3}Sn_{1/3})O_3$ sample prepared by the sol-gel method. The Sr 3*d* and Ba 3*d* spectra exhibit distinct spin-orbit splitting with a valence of 2, indicating that Sr and Ba mainly exist as divalent cations occupying the A site of the perovskite lattice. Similar to the HPT sample, the Ba 3*d* spectrum shows low- and high-binding-energy components, corresponding to lattice $Ba^{2+}$ and surface Ba–OH, respectively [30]. Compared with the HPT sample, the Ba 3*d* peaks of the sol-gel sample are more symmetric, indicating a more homogeneous local Ba chemical environment. The Ti 2*p* and Sn 3*d* spectra also exhibit characteristic spin-orbit doublets corresponding to $Ti^{4+}$ and $Sn^{4+}$ [30,31], confirming their incorporation into the B-site oxygen octahedra. The Fe 2*p* spectrum displays the characteristic $Fe^{3+}$ $2p_{3/2}$ and $Fe^{3+}$ $2p_{1/2}$ doublet, indicating that intrinsic oxygen vacancies should exist in this sample as well. Compared with the HPT sample, the Fe peaks are relatively narrower, suggesting a more uniform local coordination environment [32]. The O 1*s* spectrum can be divided into lattice oxygen and high-binding-energy oxygen components corresponding to hydroxyl groups or oxygen vacancies [33]. Compared with the HPT sample, the sol-gel sample exhibits a slightly stronger lattice oxygen component and a slightly weaker high-binding-energy oxygen component, indicating a more complete lattice oxygen environment and fewer oxygen vacancies.

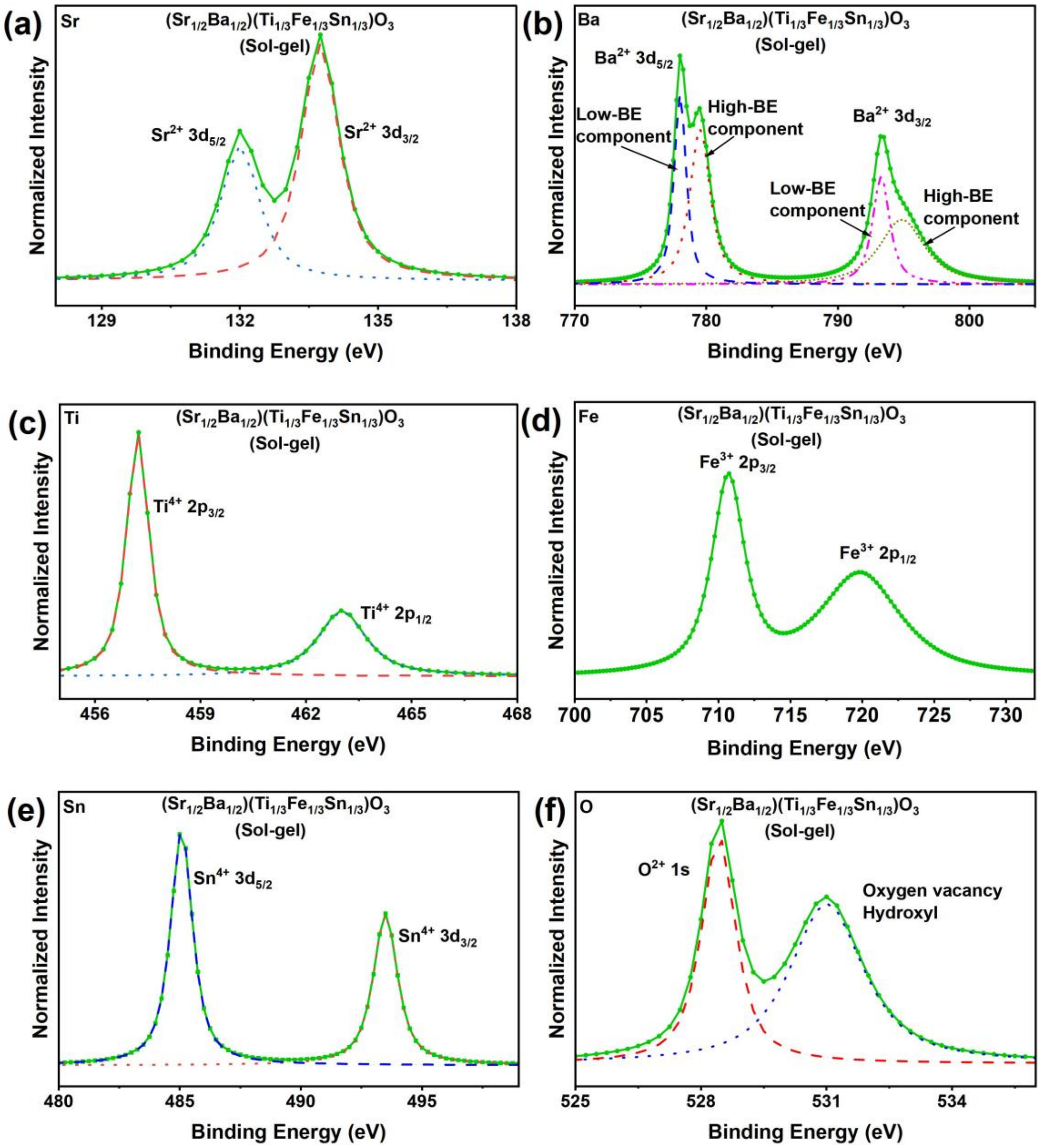

Fig. 4. The surface chemical state of elements in black high-entropy perovskite $(Sr_{1/2}Ba_{1/2})(Ti_{1/3}Fe_{1/3}Sn_{1/3})O_3$ prepared by the sol-gel method. XPS spectra of (a) Sr 3*d*, (b) Ba 3*d*, (c) Ti 2*p*, (d) Fe 2*p*, (e) Sn 3*d*, and (f) O 1*s*, along with the corresponding peak decomposition results.

To further investigate the defect-related electronic states, EPR measurements were performed for the HPT and sol-gel samples, as shown in Fig. 5, although the presence of paramagnetic $Fe^{3+}$ in this perovskite makes oxygen vacancy analysis by EPR complicated. Both samples exhibit broad EPR responses due to the presence of $Fe^{3+}$ with a turning point at $g = 2.01$ due to the presence of oxygen vacancies with unpaired electrons. EPR analysis, together with XPS O 1s and valence balance, provides complementary information on oxygen vacancies in this material. These defects and related electronic states can significantly affect the photocatalytic performance [34].

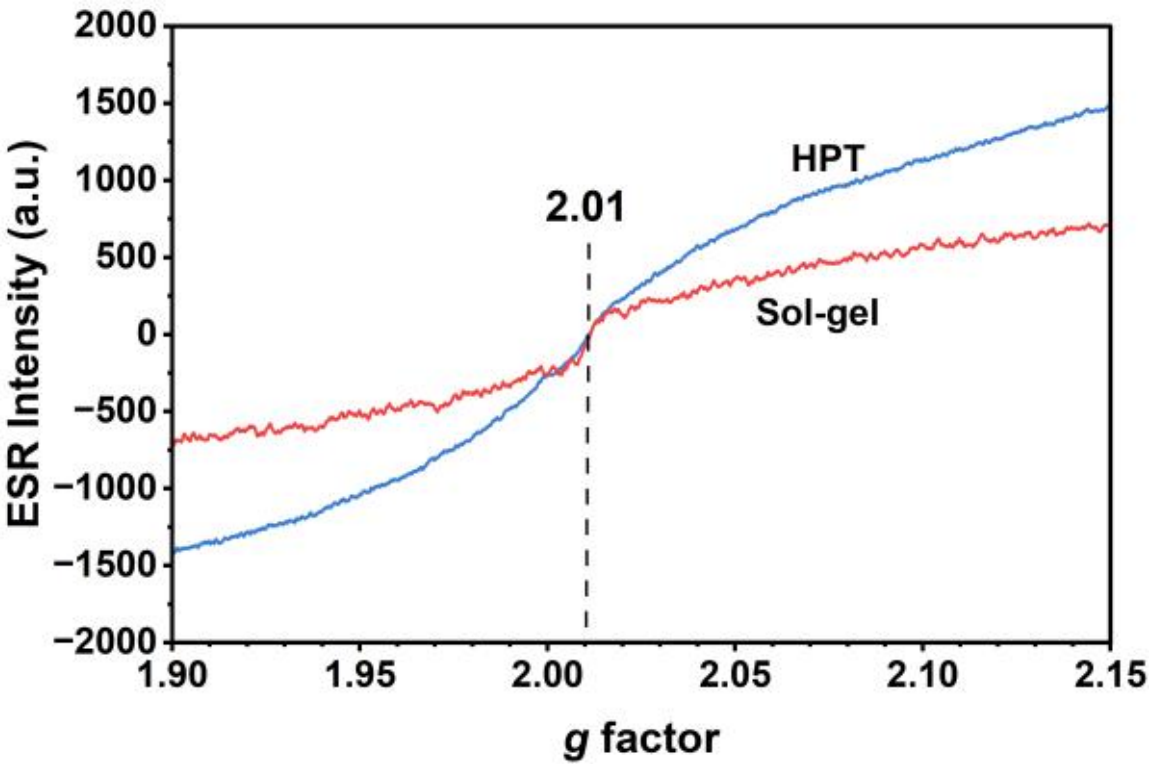

Fig. 5. The electron paramagnetic resonance in black high-entropy perovskite $(Sr_{1/2}Ba_{1/2})(Ti_{1/3}Fe_{1/3}Sn_{1/3})O_3$. EPR spectra of HPT and sol-gel samples.

## 3.4. Microstructure and Lattice Characteristics

Fig. 6 shows TEM results for (a, c, e, g) HPT and (b, d, f, h) sol-gel samples, where (a) and (b) are BF micrographs, (c) and (d) are DF micrographs, (e) and (f) are SAED patterns, and (g) and (h) are HR images and corresponding FFT analyses. Fig. 6a and 6c show that the HPT sample consists of irregular crystals within each particle. The bright regions in the DF images are relatively dispersed, indicating the presence of a large number of small grains with different orientations and grain boundaries. These structural features are related to the strong shear deformation during the HPT process [18,24]. HPT processing and subsequent sintering not only promote phase formation but also tend to introduce localized strain and grain boundaries even after high-temperature heat treatment [18,24]. Fig. 6b and 6d show that the sol-gel sample consists of relatively larger crystal sizes compared to the HPT sample, as mainly one crystal is detected within each particle. These characteristics are related to molecular-scale mixing in the sol-gel precursor and the subsequent crystallization process [17].

Fig. 6e and 6f present the SAED patterns of the HPT sample and the sol-gel sample. Both samples exhibit numerous diffraction spots, indicating that they have polycrystalline characteristics. Particularly, the SAED profile of the HPT sample exhibits concentric diffraction rings accompanied by discrete diffraction spots, confirming its smaller grain size compared to the sol-gel sample. The crystal planes labeled (001), (100), (101), (111), (002), (200), (102), and (210) are well consistent with the perovskite structure with the $Pm\overline{3}m$ space group. Importantly, no additional diffraction rings or significant spots corresponding to possible secondary crystalline phases are observed in the SAED patterns of either sample, supporting the formation of a single cubic perovskite phase within the examined regions. These findings are consistent with XRD in Fig. 1 and electron microscopy elemental mappings in Fig. 2, which show a single phase with high compositional homogeneity of photocatalytic materials. Therefore, the material in this study should be interpreted as single-phase catalysts and not as heterojunction composites [35,36]. The HR images and corresponding FFT results in Fig. 6g and 6h further reveal the local lattice structures of the two samples, which are based on the $Pm\bar{3}m$ space group. Overall, these TEM results combined with other structural analyses confirm that both the HPT and sol-gel methods can be used to prepare $(Sr_{1/2}Ba_{1/2})(Ti_{1/3}Fe_{1/3}Sn_{1/3})O_3$ with a single cubic perovskite phase, but the HPT sample exhibits more grain boundaries and local strain.

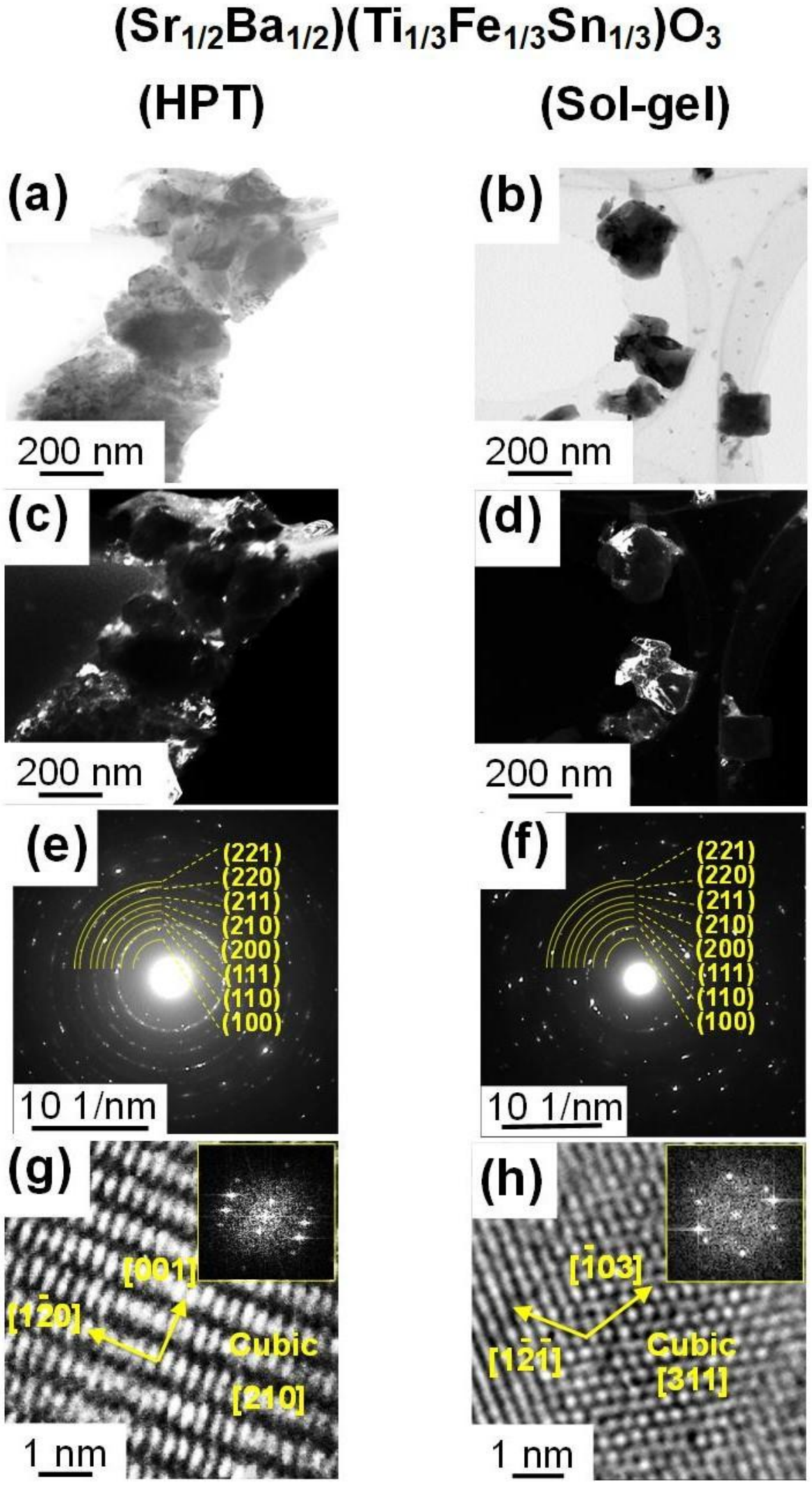

Fig. 6. The microstructural features of black high-entropy perovskite $(Sr_{1/2}Ba_{1/2})(Ti_{1/3}Fe_{1/3}Sn_{1/3})O_3$ prepared by HPT and sol-gel methods. TEM (a, b) BF, (c, d) DF, (e, f) SAED and (g, h) HR and corresponding FFT diffractograms for samples prepared by (a, c, e, g) the HPT method and (b, d, f, h) the sol-gel method.

### 3.5. Light Absorption and Band Structure

Fig. 7 shows the light absorption behavior and estimated band structure of $(Sr_{1/2}Ba_{1/2})(Ti_{1/3}Fe_{1/3}Sn_{1/3})O_3$ samples prepared by the HPT method and the sol-gel method. Fig.

7a presents the UV-vis absorption spectra of the two samples, allowing for a comparison of the light absorption behavior between the samples. Both samples exhibit similar light absorption responses in the UV region and at longer wavelengths in the visible light region. Such significant light absorption should be due to a large concentration of color centers such as oxygen vacancies [20-23], as can also be recognized from the black color of the sample (insets in Fig. 1b and 1c). In oxide-based photocatalytic systems, defect states may alter the light absorption edges and carrier behavior, but their effects typically depend on the defect type, concentration, and spatial distribution [37]. Due to the significant light absorbance of the samples and their black color, it is not possible to estimate their bandgap using the Kubelka-Munk method.

Fig. 7b shows the UPS spectrum after bias correction. The UPS spectra of the HPT and sol-gel samples are generally similar, indicating that the two samples have similar valence band electronic structures. The valence band edge versus the Fermi level in the low-binding-energy region ($E_b$) and the secondary electron cutoff edge in the high-binding-energy region ($E_0$) can be used to estimate the valence band top position versus the vacuum level as $-21.2 + (E_0 - E_b)$. The valence band top is estimated as –6.2 eV versus the vacuum level for both HPT and sol-gel samples. For perovskite oxide photocatalytic materials, the composition of the A and B sites, the $BO_6$ octahedral structure, and oxygen-related electronic states all influence band positions; however, the synthesis method does not apparently affect them significantly [38].

Fig. 7c shows the schematic band structure constructed from the UPS valence band top estimation. The bandgap of the oxide cannot be estimated using the Kubelka-Munk method due to its significant light absorbance. In particular, no reliable linear region can be obtained from the Tauc analysis, preventing an accurate determination of the optical bandgap. Future studies should use a combination of the Mott-Schottky method for measuring flat band potential, inverse photoemission spectroscopy, temperature-dependent photoluminescence or photoacoustic spectroscopy to determine the exact band structure of this perovskite [39]. Here, a bandgap range of 2 (by considering the color of the sample) to 3 eV (by considering earlier reports on high-entropy perovskites [7]) was used in Fig. 7c. Fig. 7c also compares the band positions with the chemical potentials for the $H^+$ to $H_2$ reaction (–4.4 V), the $H_2O$ to $O_2$ reaction (–5.7 V), the $CO_2$ to CO reaction (–4.5 V), and the $CO_2$ to $CH_4$ reaction (–4.3 V) [40]. Based on the band positions shown, the conduction bands of both samples satisfy a relative positional relationship for photocatalytic water splitting and $CO_2$ conversion. Photocatalytic reduction reactions require semiconductors to have a conduction band minimum position more negative than the chemical potentials for hydrogen production and $CO_2$ conversion, while oxidation reactions require a valence band top more positive than the oxygen evolution reaction [41].

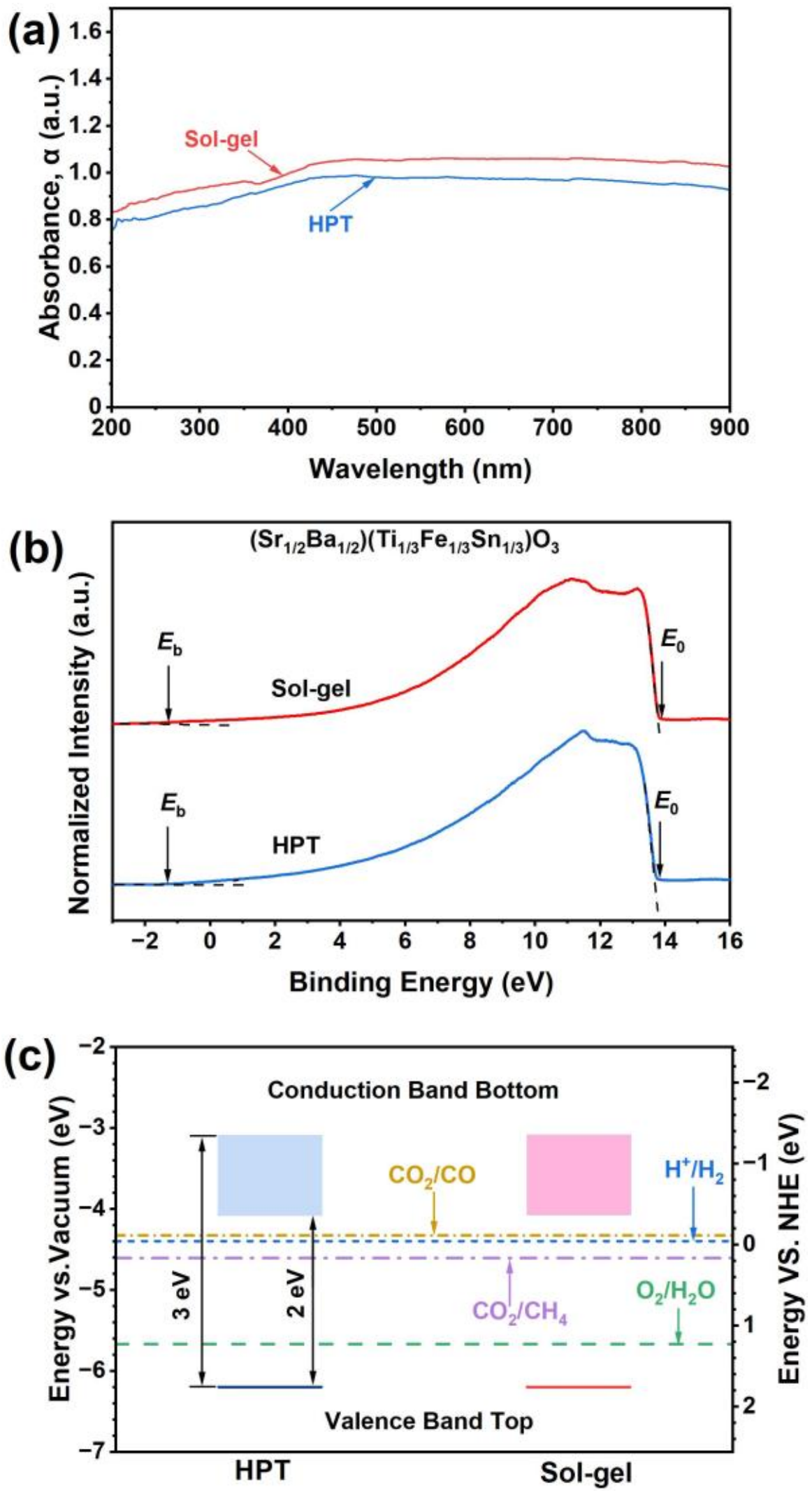

Fig. 7. Optical properties and band structure of black high-entropy perovskite $(Sr_{1/2}Ba_{1/2})(Ti_{1/3}Fe_{1/3}Sn_{1/3})O_3$ prepared by HPT and sol-gel methods. (a) UV-vis absorption spectra, (b) UPS spectra used to determine the valence band top position and (c) schematic band structure constructed by considering based on the UPS results and a bandgap expected from results in the literature (2 eV to 3 eV).

## 3.6 Photocatalytic $H_2$ Evolution and $CO_2$ Methanation

Fig. 8 shows photocatalytic hydrogen evolution using (a) the HPT sample and (b) the sol-gel sample, where the graphs show the results for a single cycle in the presence of only water, water and methanol as a sacrificial agent, and water, methanol and Pt as a co-catalyst. In the pure water system, both samples exhibit measurable $H_2$ evolution without the addition of sacrificial agents or noble-metal co-catalysts. After 180 min of irradiation, the HPT sample achieves an $H_2$ yield of approximately 0.05 mmol $g^{-1}$, whereas the sol-gel sample produces approximately 0.02 mmol $g^{-1}$. Although the hydrogen evolution rates are relatively low, these results demonstrate that $(Sr_{1/2}Ba_{1/2})(Ti_{1/3}Fe_{1/3}Sn_{1/3})O_3$ possesses overall photocatalytic water-splitting capability without requiring Pt or other noble-metal co-catalysts, which is advantageous compared with many conventional oxide and oxynitride photocatalysts [42,43]. Upon the addition of methanol, the $H_2$ evolution activity of both samples increases significantly.

After 180 min, the HPT and sol-gel samples achieve $H_2$ yields of approximately 0.75 and 0.82 mmol $g^{-1}$, respectively. Methanol acts as an efficient hole scavenger, consuming photogenerated holes and suppressing electron-hole recombination, thereby promoting proton reduction. With the addition of Pt as a co-catalyst, the $H_2$ yield decreases for both samples. This unusual decrease may be related to the non-optimized Pt deposition for the sample with low surface area, which could partially cover the intrinsic surface-active sites, thereby offsetting the expected co-catalytic effect of Pt. Nevertheless, the $H_2$ evolution observed without Pt suggests that these two catalysts can operate essentially without the need for a co-catalyst. It should be noted that the standard deviation of the gas chromatograph for three measurements was smaller than 10%, suggesting the high reliability of the measurement system. Moreover, Independent synthesis of the two samples and repeating the photocatalytic test with methanol addition and without Pt addition, indicated as Sample #2 in Fig. 8a and 8b, also confirm good reproducibility of the data.

Fig. 8c and 8d demonstrate the cycling stability of the HPT and sol-gel samples during three consecutive photocatalytic runs in the presence of water and methanol. Recycling tests provide an important assessment of photocatalyst stability during repeated use [44]. Both samples maintain nearly identical $H_2$ evolution rates, with no noticeable loss of activity after repeated use, indicating good short-term recycling stability of these catalysts. Future studies are needed to examine the stability of these catalysts over days and months.

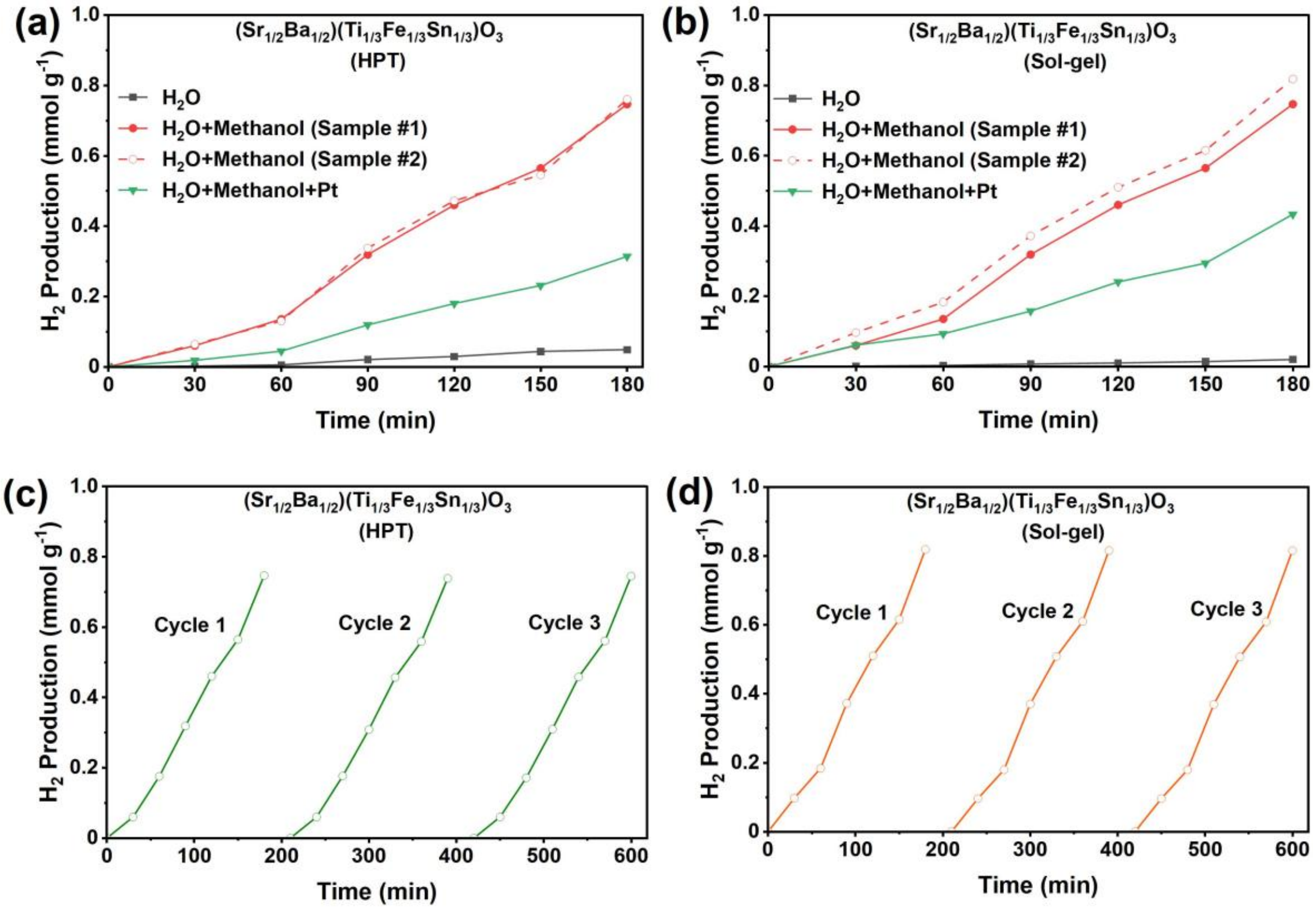

Fig. 8. Photocatalytic hydrogen production performance of black high-entropy perovskite $(Sr_{1/2}Ba_{1/2})(Ti_{1/3}Fe_{1/3}Sn_{1/3})O_3$ prepared by HPT and sol-gel methods. (a, b) $H_2$ evolution curves for a single cycle under $H_2O$, $H_2O$ + methanol, and $H_2O$ + methanol + Pt conditions. (c, d) $H_2$ evolution performance after three consecutive cycles under $H_2O$ + methanol conditions for (a, b) HPT and (b, c) sol-gel samples.

Fig. 9 illustrates the photocatalytic $CO_2$ reduction to (a, b) CO and (c, d) $CH_4$ for (a, c) the HPT sample and (b, d) the sol-gel sample. Both samples can produce CO and $CH_4$, indicating that this black high-entropy perovskite not only possesses water-reduction capability but can also drive the photocatalytic reduction of $CO_2$. The generation of $CH_4$ is particularly promising because CO production corresponds to a relatively simple two-electron process, whereas $CH_4$ production involves multi-electron reduction [40]. Regarding CO production, the sol-gel sample exhibits a higher initial rate (approximately 10.6 μmol $h^{-1}$ $g^{-1}$), but the rate declines rapidly, while the HPT sample has a lower initial rate (approximately 7.3 μmol $h^{-1}$ $g^{-1}$) but remains more stable over the long term. The steady-state CO production rate for both samples is reasonably the same (2.2 μmol $h^{-1}$ $g^{-1}$ for HPT and 1.7 μmol $h^{-1}$ $g^{-1}$ for sol-gel). For $CH_4$, the sol-gel sample exhibits significantly higher initial activity (approximately 4.3 μmol $h^{-1}$ $g^{-1}$), but it declines rapidly; the HPT sample has a lower initial activity (approximately 0.88 μmol $h^{-1}$ $g^{-1}$), but it remains more stable over time. Both samples exhibit reasonably similar steady-state $CH_4$ production rates: 0.3 μmol $h^{-1}$ $g^{-1}$ for HPT and 0.5 μmol $h^{-1}$ $g^{-1}$ for sol-gel. The time-dependent selectivity ($S$) for CO and $CH_4$ production is further shown in Fig. 9 for (e) HPT and (f) sol-gel samples. The selectivity was calculated by considering the amount ($n$) of produced CO and $CH_4$ and the number of electrons needed for their production (2 for CO and 8 for $CH_4$) [14].

$$S_{\mathrm{CH4}} = [8n_{\mathrm{CH4}}] / [8\mathrm{n}_{\mathrm{CH4}} + 2n_{\mathrm{CO}}] \times 100 \tag{1}$$

$$S_{\mathrm{CO}} = [2n_{\mathrm{CO}}] / [8\mathrm{n}_{\mathrm{CH4}} + 2n_{\mathrm{CO}}] \times 100 \tag{2}$$

Both samples, after some initial changes in the selectivity within the first 10 h of irradiation, exhibit a steady state for selectivity with a $S_{\mathrm{CH4}}/S_{\mathrm{CO}}$ of 40/60 for the HPT sample and 50/50 for the sol-gel sample. This indicates that the synthesis methods used in this study do not have a significant effect on the selectivity of this perovskite.

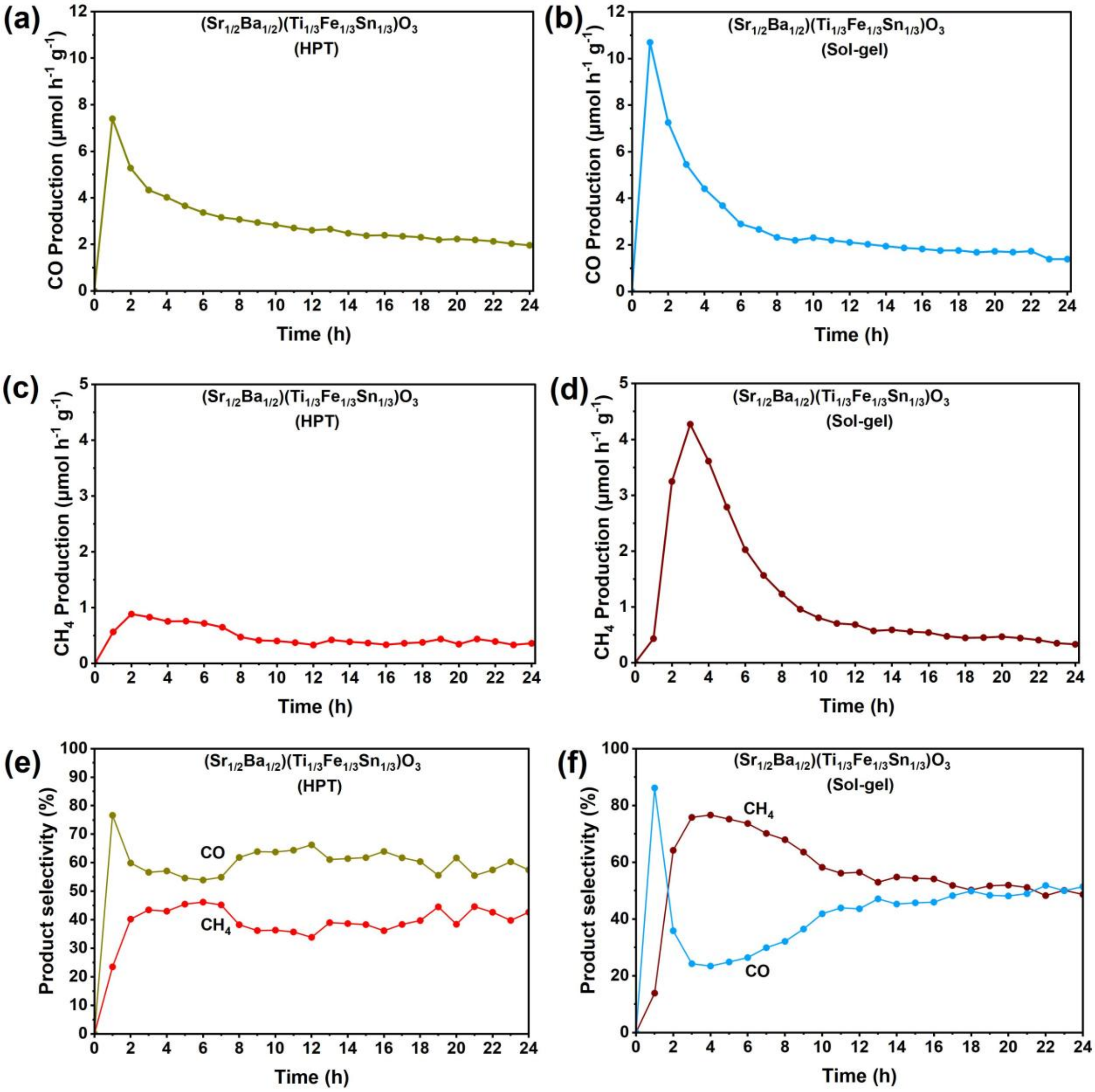

Fig. 9. Photocatalytic $CO_2$ reduction performance of black high-entropy perovskite $(Sr_{1/2}Ba_{1/2})(Ti_{1/3}Fe_{1/3}Sn_{1/3})O_3$ prepared by HPT and sol-gel methods. (a, b) CO production rate, (c, d) $CH_4$ production rate (e, f) selectivity toward CO and $CH_4$ production versus time for (a, c, e) the HPT sample and (b, d, f) the sol-gel sample.

To further evaluate the structural stability of the samples after the photocatalytic reaction, a comparative XRD analysis was conducted on $(Sr_{1/2}Ba_{1/2})(Ti_{1/3}Fe_{1/3}Sn_{1/3})O_3$ samples prepared by the HPT method and the sol-gel method before and after the cyclic hydrogen evolution reaction. As shown in Fig. 10, both samples retain the same positions of the main diffraction peaks before and after the photocatalytic reaction, and no obvious new peaks from impurity phases are observed, indicating that the samples are able to maintain their original perovskite crystal structure during the reaction.

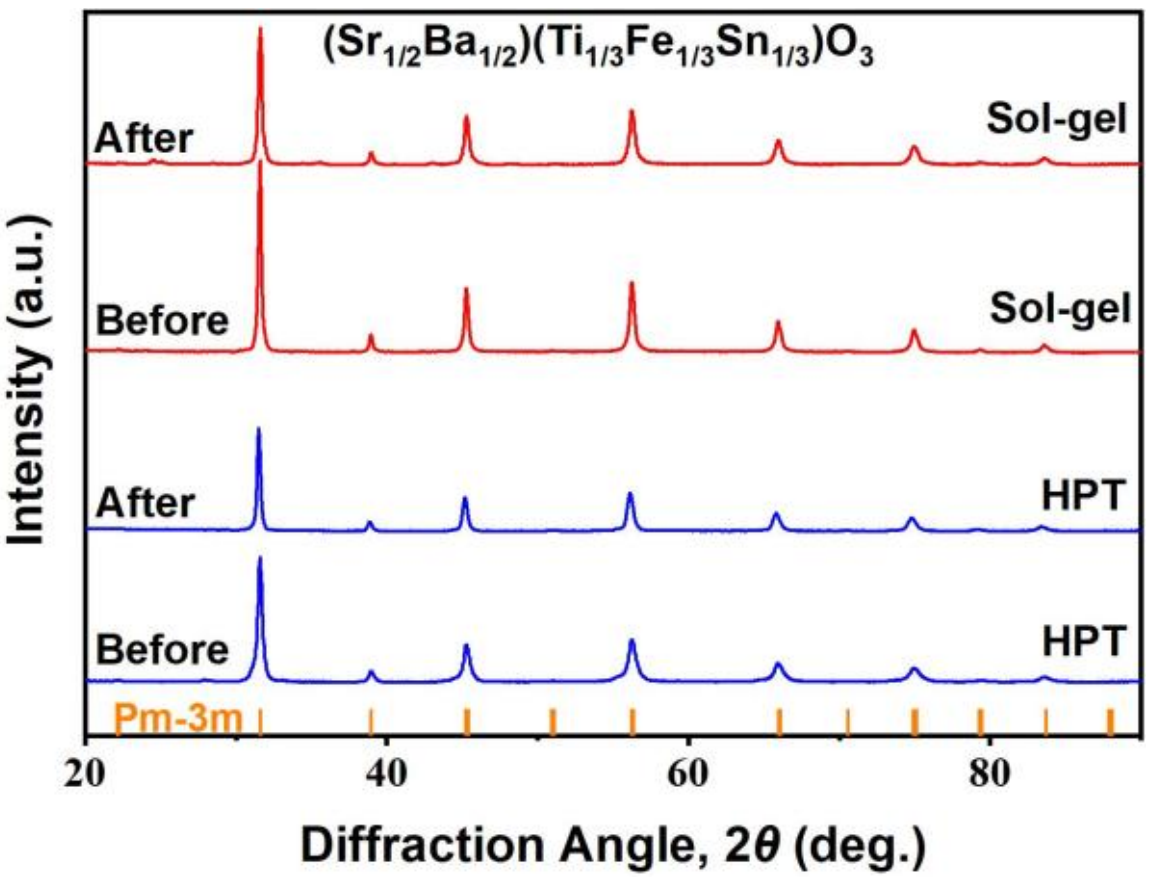

Fig. 10. The structural stability of black high-entropy perovskite $(Sr_{1/2}Ba_{1/2})(Ti_{1/3}Fe_{1/3}Sn_{1/3})O_3$ prepared by HPT and sol-gel methods after the photocatalytic reaction. XRD patterns of the HPT and sol-gel samples before and after the three cycles of photocatalytic hydrogen production.

To investigate the surface chemical stability after photocatalytic cycling, XPS spectra of the samples after three water splitting cycles were obtained, as shown in Fig. 11. Both HPT and sol-gel samples retain the characteristic $Sr^{2+}$, $Ba^{2+}$, $Ti^{4+}$, $Fe^{3+}$ and $Sn^{4+}$ signals after cycling, without obvious changes in the main chemical states. The O 1*s* spectra show slight variations after reaction, while the different oxygen environments of the two samples are still maintained. The HPT sample preserves a stronger high-binding-energy oxygen contribution, whereas the sol-gel sample retains a relatively higher lattice-oxygen contribution. These results indicate that surface chemical states of the samples remain largely stable after photocatalytic cycling, while XRD confirmed high stability of the crystal structure in the bulk of the samples.

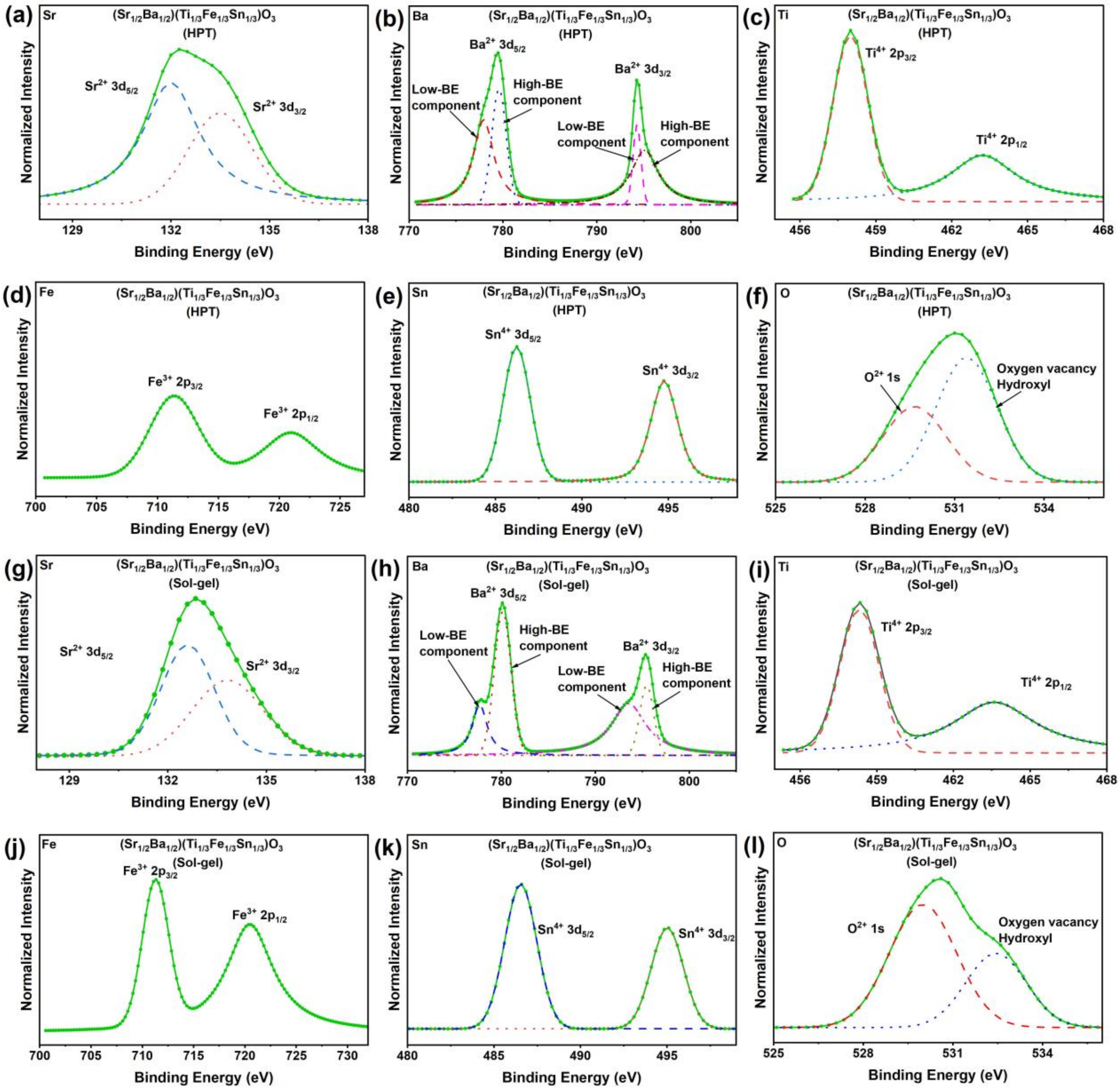

Fig. 11. The surface stability of black high-entropy perovskite $(Sr_{1/2}Ba_{1/2})(Ti_{1/3}Fe_{1/3}Sn_{1/3})O_3$ prepared by HPT and sol-gel methods after the photocatalytic reaction. XPS spectra of (a, g) Sr 3*d*, (b, h) Ba 3*d*, (c, i) Ti 2*p*, (d, j) Fe 2*p*, (e, k) Sn 3*d*, and (f, l) O 1*s*, along with the corresponding peak decomposition results for (a-f) HPT and (g-l) sol-gel samples after the three cycles of photocatalytic hydrogen production (XPS data before photocatalysis are shown in Fig. 3 and 4).

## 4. Discussion

The present study demonstrates that $(Sr_{1/2}Ba_{1/2})(Ti_{1/3}Fe_{1/3}Sn_{1/3})O_3$, a black high-entropy perovskite rich in intrinsic oxygen vacancies, can be successfully synthesized via both HPT and sol-gel methods, and exhibits co-catalyst-free photocatalytic activity for $H_2$ evolution and $CO_2$ reduction. These findings raise four important issues that warrant further discussion. First, what makes this high-entropy perovskite inherently capable of photocatalytic reactions without the need for precious-metal co-catalysts? Second, how do the oxygen vacancies and mixed electronic configuration contribute to visible-light absorption and photocatalytic activity?

Third, how do the two distinct synthesis routes (HPT versus sol-gel) modulate the structural and microstructural features, and consequently influence the photocatalytic kinetics and stability? Fourth, how does the present material compare with other photocatalysts such as perovskites and high-entropy oxides?

## 4.1. Design Principles for Co-Catalyst-Free Photocatalysis

The significance of this material for co-catalyst-free photocatalysis can be attributed to several synergistic factors arising from its designed electronic configuration and structural features. The mixed $s^0$ ($Sr^{2+}$, $Ba^{2+}$) + $d^0$ ($Ti^{4+}$) + $d^5$ ($Fe^{3+}$) + $d^{10}$ ($Sn^{4+}$) cationic configuration at the A and B sites plays a crucial role in enhancing photocatalytic activity, as reported earlier for other high-entropy catalysts [14,15]. Previous studies on high-entropy oxides have demonstrated that such mixed electronic configurations can effectively modulate the band structure, promote charge separation, and provide intrinsic active sites for surface reactions [14,15]. The incorporation of trivalent $Fe^{3+}$ ($d^5$ electronic configuration) at the B site, instead of a tetravalent cation, is particularly significant because it creates a charge imbalance that can be compensated by the formation of intrinsic oxygen-vacancy-related defects to maintain electroneutrality. Based on charge balance calculations, the intrinsic oxygen vacancy concentration is estimated to be 1/6 per formula unit of $ABO_3$, corresponding to 1/18 = 5.5% of the oxygen sites. These oxygen vacancies act as color centers responsible for the black color and extended light absorption across the visible spectrum (Fig. 7a), a feature commonly observed in black oxides [20-23]. In oxide-based photocatalytic systems, such defect states may alter the light absorption edges and carrier behavior, with their effects depending on the defect type, concentration, and spatial distribution [37].

Furthermore, the perovskite structure itself offers a flexible framework that accommodates multiple cations while maintaining structural stability [38]. Moreover, its intrinsic polarizability and charge carrier mobility facilitate the separation and migration of photo-generated electrons and holes [4,38]. The incorporation of the high-entropy concept further enhances the stability of the perovskite through configurational entropy stabilization, which lowers the Gibbs free energy and suppresses phase decomposition during photocatalytic reactions [16]. This stability is experimentally confirmed by the preserved bulk crystal structure and surface states after prolonged photocatalysis (Fig. 10 and 11), consistent with earlier reports on high-entropy ceramics [16]. Collectively, these features enable the present perovskite to achieve co-catalyst-free photocatalytic performance, which is advantageous compared with many oxide and oxynitride photocatalysts that require noble metals such as Pt to promote proton reduction [40-45].

## 4.2. Role of Oxygen Vacancies in Photocatalytic Activity of Black Perovskite

To illustrate the structural origin of the oxygen vacancies and their role in enabling high-activity photocatalysis, Fig. 12a presents a comparative crystal structure schematic of conventional $BaTiO_3$ (without oxygen vacancies) and the present black high-entropy perovskite (with intrinsic oxygen vacancies). In $BaTiO_3$, the B-site is occupied by $Ti^{4+}$ only, resulting in a fully stoichiometric oxygen sublattice. In contrast, the substitution of $Fe^{3+}$ at the B site in the high-entropy perovskite creates oxygen vacancies that disrupt the local charge balance. These defect states extend the light absorption into the visible range, as confirmed by the black color (Fig. 1b and 1c) and the UV-vis spectra (Fig. 7a). The intrinsic oxygen vacancies (~5.5% of oxygen sites) introduce defect states within the bandgap, which extend the light absorption into the visible region, resulting in a higher light absorbance compared to reference $BaTiO_3$ (Fig. 12b). The photocatalytic activity comparison for $H_2$ production between the black high-entropy perovskite and $BaTiO_3$ (Fig. 12c) further confirms that the presence of oxygen vacancies is essential for achieving enhanced photocatalysis. While $BaTiO_3$ exhibits negligible $H_2$ production without a co-catalyst, the black high-entropy perovskite demonstrates co-catalyst-free activity, highlighting the critical role of defect engineering in photocatalysis. Although the bandgap could not be measured, all experiments suggest that the mixed $s^0 + d^0 + d^5 + d^{10}$ electronic configuration provides a favorable energy-level arrangement. The exact conduction-band position could not be experimentally established, but the observed $H_2$ evolution and $CO_2$ reduction indicate sufficient reduction ability of the photoexcited electrons for these reactions [40,41].

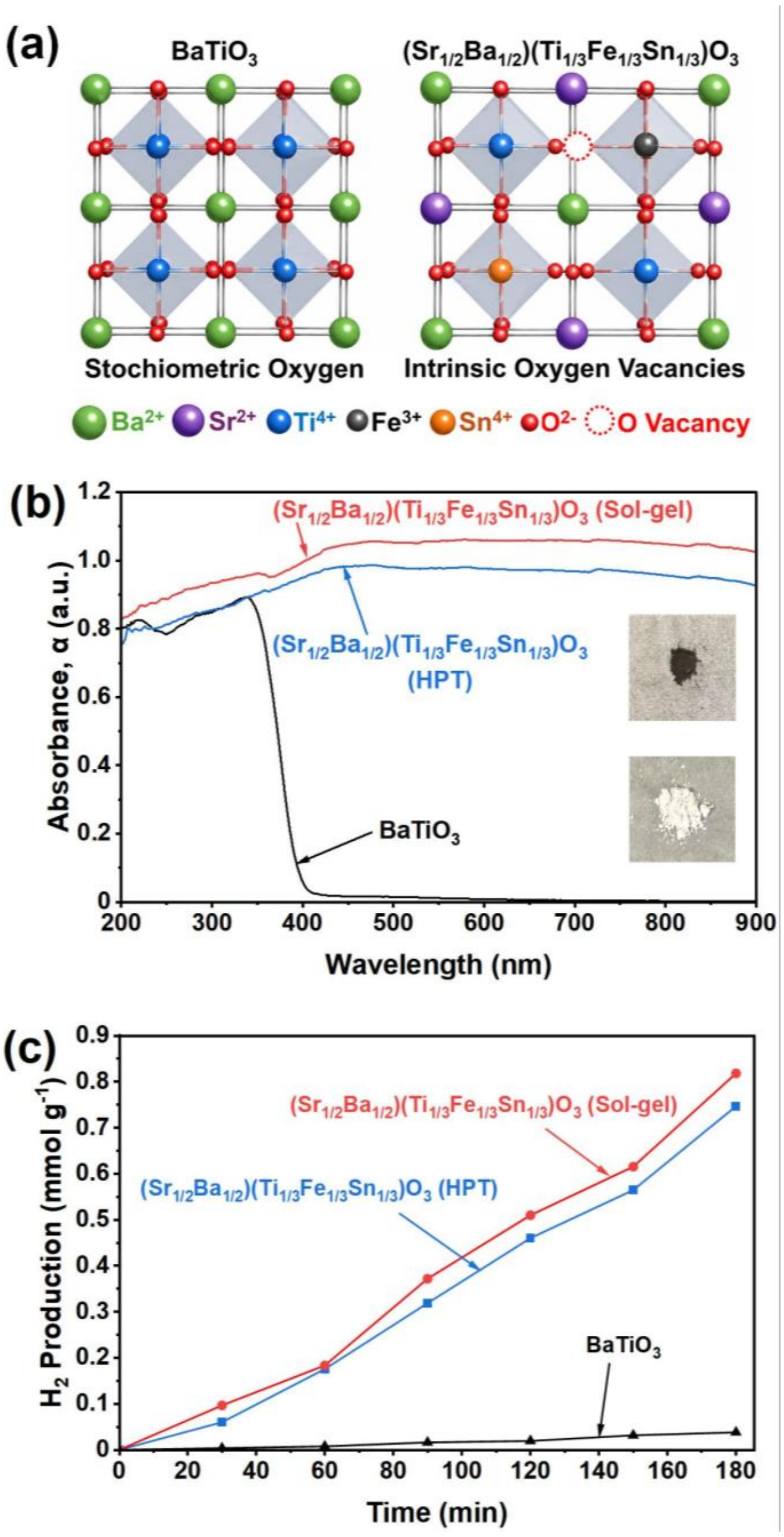

Fig. 12. Comparison of crystal structure, light absorption, and photocatalytic activity of conventional $BaTiO_3$ and black high-entropy perovskite $(Sr_{1/2}Ba_{1/2})(Ti_{1/3}Fe_{1/3}Sn_{1/3})O_3$. (a) Schematic crystal structures of $BaTiO_3$ (left) with a fully occupied oxygen sublattice and the black high-entropy perovskite (right) with intrinsic oxygen vacancies (5.5% of oxygen sites). (b) UV-vis absorption spectra and (c) photocatalytic $H_2$ evolution from water splitting without a co-catalyst under identical conditions for $BaTiO_3$ and $(Sr_{1/2}Ba_{1/2})(Ti_{1/3}Fe_{1/3}Sn_{1/3})O_3$ prepared by HPT and sol-gel methods. Insets in (b) are the appearance of $BaTiO_3$ and the high-entropy perovskite.

## 4.3. Synthesis Route Effect on Structure and Photocatalysis

Regarding the third question, despite both synthesis routes yielding the same single-phase cubic perovskite structure with homogeneous elemental distribution, they produce distinct microstructural features that lead to observable differences in photocatalytic behavior. The sol-gel method, which relies on molecular-level precursor mixing followed by thermally driven crystallization, yields larger crystallites with sharper XRD and Raman peaks, indicating superior crystallinity, fewer lattice defects, and a more continuous lattice structure [17]. In contrast, the HPT method, which combines severe plastic deformation with subsequent sintering, introduces enhanced lattice strain, abundant grain boundaries, and a higher concentration of oxygen vacancies, as evidenced by broader XRD peaks, more irregular Raman spectra, and a higher proportion of defect-associated oxygen species in XPS O 1*s* spectra [14,18,24].

These structural differences translate into different photocatalytic kinetics. The sol-gel sample exhibits higher initial rates for $CO_2$ reduction to CO (10.6 versus 7.3 $\mu mol\ h^{-1}\ g^{-1}$) and $CH_4$ (4.3 versus 0.88 $\mu mol\ h^{-1}\ g^{-1}$), benefiting from its superior crystallinity that facilitates efficient charge carrier transport and reduces bulk recombination centers [40]. The higher crystallinity of the sol-gel sample allows more photo-generated electrons to reach the surface for reduction reactions [37]. Conversely, the HPT sample, with its abundant grain boundaries and defect sites, shows more stable long-term performance, particularly in $CO_2$ conversion. These structural features can enhance reactant adsorption, provide additional active sites, and maintain reaction centers over extended periods [24]. Grain boundaries in the HPT sample may also act as homojunctions that facilitate charge separation by providing pathways for electron migration while holes remain trapped at defect sites, reducing recombination [46]. Importantly, both samples achieve similar steady-state reaction rates, suggesting that while the synthesis route affects the initial kinetics and stability, the intrinsic catalytic capability governed by the electronic structure ultimately determines the overall photocatalytic yield.

## 4.4. Comparison with Other Photocatalysts

Regarding the fourth question, Table 1 compares the photocatalytic performance of the present black high-entropy perovskite with some photocatalysts, including conventional perovskites $BaTiO_3$ and $LiTaO_3$ [47], and high-entropy photocatalysts $TiZrHfNbTaO_{11}$ [7], $TiZrNbTaGaO_{10.5}$ [12] and $TiNbTaGaCsO_9$ [14]. It should be noted that all data in Table 1 were achieved without Pt co-catalyst additions. Moreover, since photocatalytic activity is affected by various parameters, the data were selected from the current authors' works to ensure a fair comparison. Under identical conditions (300 W Xe lamp, 1.5 $W\ cm^{-2}$, methanol as sacrificial agent with no co-catalyst), the HPT and sol-gel samples achieve $H_2$ yields of approximately 0.273 and 0.249 $mmol\ g^{-1}\ h^{-1}$, respectively. While these values are moderate and lower than benchmarks like P25 + Pt, they are higher than $H_2$ yields for $BaTiO_3$ (0.013 $mmol\ g^{-1}\ h^{-1}$) and $LiTaO_3$ (0.060 $mmol\ g^{-1}\ h^{-1}$) perovskites and $TiZrHfNbTaO_{11}$ (0.000 $mmol\ g^{-1}\ h^{-1}$), $TiZrNbTaGaO_{10.5}$ (0.096 $mmol\ g^{-1}\ h^{-1}$) and $TiNbTaGaCsO_9$ (0.267 $mmol\ g^{-1}\ h^{-1}$) high-entropy oxides without Pt addition. The comparison with $BaTiO_3$ (Fig. 12c) is particularly instructive because $BaTiO_3$, a widely studied perovskite photocatalyst [42], and was used as a reference in this study to design the black high-entropy perovskite. The comparison of these two perovskites unequivocally demonstrates that the integration of high-entropy design with oxygen-vacancy engineering is an effective strategy to overcome the inherent limitations of perovskite photocatalysts.

Future optimization of surface area and morphology, currently limited by the HPT and sol-gel synthesis routes, is expected to further enhance performance. The large particle sizes (Fig.

2) are expected to limit the accessible surface area and the number of surface-active sites, which may reduce the overall photocatalytic efficiency. Based on the SEM-derived specific surface areas of 0.21 $m^2\ g^{-1}$ and 0.08 $m^2\ g^{-1}$ for the HPT and sol-gel samples, $H_2$ evolution activities per surface area unit are approximately 1.21 and 3.31 mmol $m^{-2}\ h^{-1}$ for the HPT and sol-gel samples, respectively. A higher activity for the sol-gel sample should be due to its better crystallinity in both bulk and particle surfaces. Employing alternative chemical synthesis methods [48,49] to produce nanoparticles with higher surface areas, while retaining the high-entropy structure and oxygen vacancies, could significantly improve photocatalytic activity. Additionally, further tuning of the A-site and B-site compositions, guided by the design principles established in this study, may yield even more active co-catalyst-free high-entropy perovskites for solar energy conversion.

Table 1. Comparison of the activity of black high-entropy perovskite $(Sr_{1/2}Ba_{1/2})(Ti_{1/3}Fe_{1/3}Sn_{1/3})O_3$ for photocatalytic hydrogen production from water with some other photocatalysts without co-catalyst addition.

| Composition | Catalyst Type | $H_2$ production (mmol $g^{-1}\ h^{-1}$) | References |
| --- | --- | --- | --- |
| $(Sr_{1/2}Ba_{1/2})(Ti_{1/3}Fe_{1/3}Sn_{1/3})O_3$ HPT | Black high-entropy perovskite | 0.249 | This study |
| $(Sr_{1/2}Ba_{1/2})(Ti_{1/3}Fe_{1/3}Sn_{1/3})O_3$ Sol-gel | Black high-entropy perovskite | 0.273 | This study |
| $BaTiO_3$ | Perovskite | 0.013 | This study |
| $LiTaO_3$ | Perovskite | 0.060 | [47] |
| $TiZrHfNbTaO_{11}$ | High-entropy oxide | 0.000 | [7] |
| $TiZrNbTaGaO_{10.5}$ | High-entropy oxide | 0.096 | [12] |
| $TiNbTaGaCsO_9$ | High-entropy oxide | 0.267 | [14] |

## 4. Conclusion

In this study, high-pressure torsion and sol-gel methods are successfully employed to synthesize a black high-entropy perovskite $(Sr_{1/2}Ba_{1/2})(Ti_{1/3}Fe_{1/3}Sn_{1/3})O_3$. The effects of the synthesis routes on structure, surface chemistry, electronic structure, and photocatalytic performance are compared. Both samples form the target single cubic phase of $ABO_3$-type perovskite, but the sol-gel sample exhibits better crystallinity, and the high-pressure torsion sample displays more pronounced lattice strain and defects. X-ray photoelectron spectroscopy suggests a large concentration of oxygen vacancies due to the presence of trivalent $Fe^{3+}$ cations with a $d^5$ electronic configuration in the B site of the perovskite.

Both samples exhibit large light absorbance in both UV and visible ranges, while ultraviolet photoelectron spectroscopy suggests that they have similar electronic structures. Photocatalytic experiments show that both samples can produce $H_2$ from water and CO and $CH_4$ from $CO_2$ without the use of noble metal co-catalysts. The overall photocatalytic yield is similar for the two samples, although the initial reaction kinetics are synthesis-dependent. This study provides a reference for the design of black high-entropy perovskite photocatalytic materials without precious metal co-catalysts by integration of $s^0$ cations in the A site and $d^0 + d^5 + d^{10}$ cations on the B site.

## CRediT Authorship Contribution Statement

All authors: Conceptualization, Methodology, Investigation, Validation, Writing – review & editing.

## Declaration of Competing Interest

The authors declare no competing financial interests or personal relationships that can affect the research presented in this manuscript.

## Data availability

All the data presented in this article are available upon request to the corresponding authors.

## Acknowledgments

The author Chenbo Gao appreciates the China Scholarship Council (CSC No.202508530176) for providing a scholarship to study in Japan. This research is supported in part by the ASPIRE initiative of the Japan Science and Technology Agency (JST) (JPMJAP2332).